%% file: main.tex
\documentclass[12pt]{iopart}
\makeatletter
\long\def\@makecaption#1#2{%
  \vskip 6pt
  {\small\rm
   \parindent=0pt \hangindent=0pt \hangafter=0
   \noindent #1 #2\par}%
  \vskip 6pt}
\makeatother
\usepackage{graphicx}
\usepackage{float}
\usepackage{booktabs}
\usepackage{amssymb}
\usepackage{amssymb}
\usepackage{xcolor}
\usepackage{lineno}
\usepackage{array}
\usepackage{url}
\usepackage{cite}
\newcommand{\pt}{\ensuremath{p_{\mathrm{T}}}}

\newcommand{\hzz}{\ensuremath{H \to ZZ^{*} \to 4\ell}}
\newcommand{\auc}{\ensuremath{\mathrm{AUC}}}

\newcommand{\appendixTocNumber}[1]{#1\quad}

\begin{document}
\title[]{From experiment-native collider data to tokens: an experiment-agnostic pipeline for event-level tokenization at the LHC}
%\title[Event-level tokenization of collider data]{From raw collider data to tokens: an experiment-agnostic pipeline for event-level tokenization at the LHC}

\author{Merve Nazlim Agaras$^{1}$, Viviana Cavaliere$^{2}$, Haider Abidi$^{1}$, Paolo Calafiura$^{3}$, Gabriele D'Amen$^{1}$, Binbin Dong$^{4}$, Julien Esseiva$^{3}$, Walter Hopkins$^{5}$, Michael Kagan$^{6}$, Samuel Klein$^{6}$, Jeffrey Krupa$^{6}$, Zachary Marshall$^{3}$, Polina Moskvitina$^{5}$, Ganesh Parida$^{1}$, Rongqian Qian$^{4}$, Reinhard Schwienhorst$^{4}$, Andrea Sciandra$^{1}$, Punit Sharma$^{1}$, Beojan Stanislaus$^{3}$ and Zhaoyu Yang$^{1}$}

\address{$^{1}$ Brookhaven National Laboratory, Upton, NY 11973, United States of America}
\address{$^{2}$ Dipartimento di Fisica e Astronomia, Università di Bologna and INFN, Bologna, Italy}
\address{$^{3}$ Lawrence Berkeley National Laboratory, Berkeley, CA 94720, United States of America}
\address{$^{4}$ Michigan State University, East Lansing, MI 48824, United States of America}
\address{$^{5}$ Argonne National Laboratory, Lemont, IL 60439, United States of America}
\address{$^{6}$ SLAC National Accelerator Laboratory, Menlo Park, CA 94025, United States of America}

\ead{merve.nazlim.agaras@cern.ch}

\begin{abstract}

Foundation models built on discrete tokens require collider data in the form of token sequences, yet existing tokenization studies have focused mostly on the constituents of individual jets. A collision event, by contrast, contains several types of objects, each described by its own set of features. We describe an end-to-end, experiment-agnostic pipeline that converts Large Hadron Collider (LHC) data from experiment-native formats into tokenized datasets, built around a two-layer schema that separates quantities defined identically across experiments from experiment-specific ones. Each object is encoded by its type-specific residual vector-quantized variational autoencoder (RVQ-VAE) into four discrete codes, which together occupy one position in the event sequence. We demonstrate the pipeline on ATLAS and CMS Open Data. An event transformer pre-trained on approximately 200~million ATLAS collision events and fine-tuned to separate $H \to ZZ^{*} \to 4\ell$ signal from continuum $ZZ^{*}$ background in simulation reaches an AUC of 0.980, compared with 0.863 when trained from
scratch and 0.992 for a continuous-input reference. In CMS simulation, with CMS-specific tokenizers, initializing from the ATLAS encoder raises the AUC from 0.889 to 0.905, compared with 0.915 for a continuous-feature MLP. These results indicate that the tokenized event
representation supports pre-training and encoder transfer between experiments, a first step toward cross-experiment foundation models in collider physics.

\end{abstract}

\noindent{\it Keywords \/}: foundation models, tokenization, vector
quantization, transformers, LHC, open data, self-supervised learning

\submitto{Machine Learning: Science and Technology}

\maketitle
\tableofcontents
% \linenumbers
\input{introduction}

\input{datapipeline}
\input{eventleveltokenization}

\section{Event model and masked pre-training}
\label{sec:event-model}
\input{eventmodel}

\section{CMS transfer}
\label{sec:cms}
\input{cmstransfer}

\section{Discussion and conclusions}
\label{sec:outlook}
\label{sec:conclusions}

We have presented an end-to-end, experiment-agnostic pipeline that carries
collider data from experiment-native formats to transformer-ready tokenized
datasets, and an event-level tokenization scheme in which each object type
has its own residual VQ-VAE with four codebooks. The four codes of each
object occupy a single position in a typed event sequence. Converters and
tokenizers have been implemented for both ATLAS and CMS. The scheme
represents complete, heterogeneous collision events, including leptons,
photons, jets, taus, and tracks, together with event-level context such as
the missing transverse momentum.

At the object level, the four-stage tokenizers reproduce the input
distributions with a relative $\pt$ width $R_{\pt}$ between 1.95\% and
3.31\% for the six ATLAS object types and between 1.31\% and 2.91\% for the
five CMS object types. The interquartile ranges of the angular residuals
are less than 0.09 in $\eta$ and 0.12~rad in $\varphi$ for all types of objects.

On the ATLAS $\hzz$ benchmark, masked pre-training on approximately
200 million unlabeled collision events improves the \auc{} of the
tokenized model from $0.863\pm0.005$ to $0.980\pm0.002$ at the
available labeled sample size. The
fine-tuned result is averaged over three pre-training runs; the quoted
uncertainties reflect the finite test sample. The event model
therefore learns information from unlabeled collision data that transfers
to a physics task defined on simulation. The from-scratch result comes from
a single run. We used three downstream training seeds to assess the variation in AUC
for both training from scratch and fine-tuning from a fixed pre-trained
checkpoint. Other physics tasks, the
effect on the expected discovery significance, and the dependence on the
amount of labeled data remain future work.

The fine-tuned continuous-input reference reaches $0.992\pm0.001$, so the
tokenized representation retains most, but not all, of the discriminating
information. The origin of the remaining gap has not been established. One
plausible contribution is the residual smearing of the lepton kinematics
introduced by quantization, which propagates into the invariant masses that
carry most of the discriminating power in this channel. Object
reconstruction and downstream classification are therefore complementary
checks: reproducing individual feature distributions does not by itself
establish that their event-level correlations remain useful. The natural next
steps include studying the dependence on codebook size and number of
residual stages, extending the scheme to sub-object information (jet
constituents and track hits), and adding downstream tasks, including
jet-sensitive ones and anomaly detection.

The pipeline was built for cross-experiment training, and the CMS study
provides a first test. With experiment-specific tokenizers, initializing the
event transformer from ATLAS pre-training improves the \auc{} on the CMS
$\hzz$ benchmark from $0.889\pm0.002$ to $0.905\pm0.002$ relative to random
initialization, even though the token, type, and position embeddings are
not transferred. This is consistent with part of what the transformer
learns, how to relate objects within an event, carrying over between
detectors even when the token vocabularies do not. The study covers a single
task, the from-scratch baseline is a single run, and joint pre-training on
data from both experiments has not yet been attempted. The natural next
steps are repeated trainings, CMS pre-training on collision data, and a
shared pre-training corpus with explicit experiment conditioning, in which
transfer across experiments (train on one, fine-tune or evaluate on the
other) provides a quantitative measure of cross-experiment generalization.

% The most consequential next step, however, is the one the pipeline was
% built for: cross-experiment training. The common schema and metadata
% conventions are designed so that tokenized events from additional
% experiments can enter a shared pre-training corpus, with explicit
% experiment conditioning. This paper demonstrates the ATLAS implementation
% only; joint training and transfer across detectors have not yet been
% evaluated. The benchmark protocol of Section~\ref{sec:benchmark} extends
% naturally to this setting, with transfer across experiments (train on one,
% fine-tune or evaluate on another) providing a quantitative measure of
% cross-experiment generalization.

\ack
This work was supported by the U.S. Department of Energy, Office of Science,
Office of High Energy Physics, through the American Science Cloud (AmSC)
Intelligent Data Activities Pilot (TREASURE), under contract DE-SC0012704
with Brookhaven National Laboratory.

\section*{Data availability statement}
The converter, tokenizers, and training code, together with the curated
tokenized datasets, will be made publicly available at
\url{https://github.com/Treasure-AmSC}. The underlying ATLAS collision and
simulation samples~\cite{atlasopendata,atlasopendata2015,atlasopendata2016,atlasopendataHiggsMC,atlasopendataEWMC}
and CMS simulation
samples~\cite{cms_DYJetsToLL_UL16,cms_TTTo2L2Nu_UL16,cms_TTToSemiLeptonic_UL16,cms_GluGluHToTauTau_UL16,cms_QCDEMEnriched_UL16,cms_DiPhotonJetsBox_UL16}
are available from the CERN Open Data portal.

\clearpage
\section*{References}
\bibliographystyle{iopart-num}
\bibliography{references}

\clearpage
\appendix
\input{q4-reconstruction-appendix}

\end{document}

%% file: introduction.tex
\section{Introduction}
\label{sec:intro}
The success of large language models (LLMs) rests on a key pre-processing step:
the conversion of unstructured input into a sequence of discrete tokens drawn from a finite vocabulary. This step, called tokenization~\cite{mielke2021tokenization}, is the gateway to the
implementation of modern self-supervised learning such as masked-token prediction
\cite{devlin2019bert}, autoregressive generation \cite{radford2019gpt2},
and transfer learning through fine-tuning. %While tokenization is a prerequisite for the implementation of these techniques, it a guarantee: each element of that machinery must be re-engineered for the structure of the data at hand, beginning with the tokenizer itself.
These techniques are increasingly explored in high-energy physics (HEP). Although HEP experiments produce some of the largest scientific datasets in existence \cite{bigdata}, applications of machine learning in HEP have traditionally been task-specific: custom models are trained from scratch on labeled simulation for each task.
An alternative, now standard in natural language processing, is a \emph{foundation model}: a large model pre-trained once on broad data and then fine-tuned for a variety of specialized tasks \cite{bommasani2021foundation}. 

\begin{figure}
    \centering
   \includegraphics[width=0.6\textwidth]{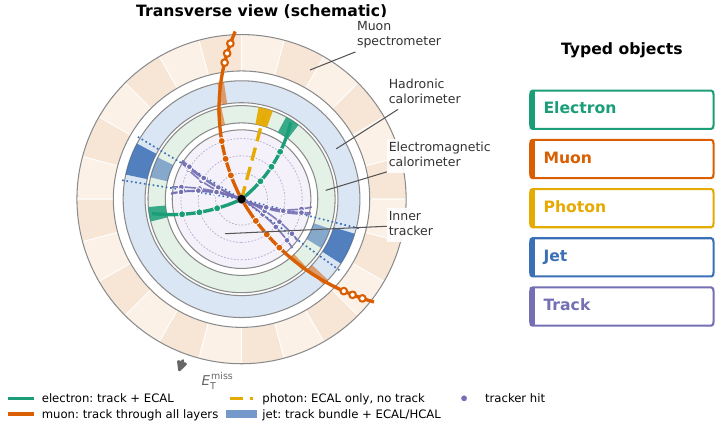}
    \caption{Schematic view of an event and objects that appear in a typical HEP detector.}
    \label{fig:event}
\end{figure}

Building a foundation model for HEP first requires a common representation for the data. Collider data are organized according to physics-driven conventions
that were not designed with the training of large AI models in mind. At the
Large Hadron Collider (LHC) at CERN, for example, the basic unit of processed
data is the \emph{event}: a complete snapshot of the detector response to a
single crossing of two proton bunches (a \emph{bunch crossing}), during which
one or more proton--proton collisions take place. Each event records the response of the sub-detectors to all particles produced in the collision ~\cite{atlas2008detector, cms2008detector} (see Figure \ref{fig:event}).

% \\\textbf{IMAGE OF THE STRUCTURE OF AN EVENT?}\\
Reconstruction algorithms ~\cite{CMS_PF_2017,ATLAS_PF_2017} combine these signals into a set of heterogeneous objects that represent single particles (such as electrons, muons, photons, taus, etc.) or more complex aggregates of particles, such as jets (collimated sprays of particles originating from quarks and gluons). Each object type is described by a different set of features representing different physical quantities of the reconstructed particles. Additionally, the number of objects of any given type varies from event to event, due to the statistical nature of particle interaction and their decay.

Applying modern AI techniques to HEP data therefore requires a dedicated pre-processing step. While LLMs operate on text built from discrete symbols drawn from a fixed vocabulary, collider events are built from continuous, heterogeneous objects with no intrinsic vocabulary at all. Moreover, the structure that guides learning differs fundamentally. For text, the structure is sequential, which provides a natural self-supervised task to predict the next token. For collider events, a set of particles has no meaningful order, so there is no analogous “next particle” to predict. The strongest priors come instead from physics, namely Lorentz invariance, energy–momentum conservation, and detector geometry \cite{bogatskiy2022symmetry}.
% Moreover, where language models exploit a natural self-supervised objective at internet scale, ``the next particle" has no intrinsic meaning, and the strongest priors on collider data are not syntactic but physical: Lorentz invariance, energy–momentum conservation, and detector geometry \cite{bogatskiy2022symmetry}. 

Subword tokenizers~\cite{schuster2012wordpiece, kudo2018sentencepiece} such as byte-pair encoding \cite{sennrich2016subword}, the standard in natural language processing, operate on discrete symbols and cannot be applied to continuous detector data, and a physics-specific tokenizer must be designed. Bridging the gap between this representation and the discrete sequences used by discrete-token foundation-model architectures is the central data-engineering challenge addressed in this paper. A suitable tokenization would make these techniques available for the study of fundamental questions in HEP. Tokenization will allow mapping of events onto a finite vocabulary, placing collider data in the same language-like space as Large Language Models (LLMs), giving direct access to their training objectives, architectures and infrastructure. A learned codebook also acts as a compression algorithm, aiming to retain physically relevant information in a compact representation of very large datasets~\cite{vandenoord2017vqvae}. Finally, it makes multimodal models straightforward as inputs of different types, such as object classes, detector levels or text, become tokens in a single sequence processed by one model.

\subsection{State of the art}
Tokenization of collider data was introduced with masked particle
modelling (MPM)~\cite{golling2024mpm}, which applies the training strategy of
BERT~\cite{devlin2019bert} to jets: a fraction of the constituents is hidden,
and a transformer is trained to predict their discrete codes, obtained with a vector-quantized variational autoencoder (VQ-VAE) ~\cite{vandenoord2017vqvae}. Building on this tokenization,
OmniJet-$\alpha$~\cite{birk2024omnijet} used constituent tokens for
GPT-style~\cite{radford2019gpt2} generative pre-training, with later work
refining the pre-training strategy~\cite{birk2026enhancing}. Token-based
models have also been developed for calorimeter
showers~\cite{birk2025omnijetalphac,birk2026spade} and for charged-particle
tracking~\cite{huang2024trackinglm}.

Discrete prediction targets were later compared with continuous
reconstruction objectives for masked particle
modelling~\cite{leigh2024tokenization}. The tokenizer itself was studied
systematically in Ref.~\cite{krupa2026precision}, which quantifies the
trade-off between compression and fidelity for tracks, topoclusters and
calorimeter cells. Tokenization has also been used to combine different kinds
of data in a single model. Ref.~\cite{kakati2026prompting} tokenizes several
detector- and truth-level modalities associated with a jet and trains one
model to map any subset of them to any other.

All of these approaches operate at the level of a single jet or shower. A collision event is different, since it contains several kinds of
reconstructed objects (e.g., electrons, muons, photons, taus, jets, tracks), each
described by its own set of features. At the event level, pre-trained models
have so far learned continuous representations of these object
collections~\cite{kishimoto2023pretraining,wildridge2024bumblebee,ho2024pretrained,hsu2026evenet}.
Discrete event representations have been used for anomaly
detection~\cite{visive2026eventtokenizationmaskedtokenprediction,visive2026maskedtoken},
but only for specific final states and with a single kinematic representation
shared by all object types.

\subsection{TREASURE project}
\label{sec:Treasure-project}
Among its goals, the TREASURE project (\textit{Tokenized Representations for Energy-frontier AI Searches via Understanding and REasoning}) addresses the case left open by these works:
tokenizing events whose object types have different, type-specific feature sets.
An electron, for example, is described by its kinematics together with identification and isolation variables, a jet by its kinematics, mass and flavour-tagging scores, and a charged track by its helix and fit-quality parameters.
%~\cite{ATLAS_egamma_2019, ATLAS_muon_2016,ATLAS_JES_2021,CMS_egamma_2021,CMS_muon_2018,CMS_JES_2017}. 
These feature sets differ in both size and meaning, so a single shared tokenizer would have to either discard type-specific information or pad all objects to a common format. We train a separate residual vector-quantized variational autoencoder (RVQ-VAE) for each object type and represent each object
by four residual codes. The event transformer combines the four code
embeddings at a single sequence position and adds learned type and
position embeddings. Each object is tokenized independently using only its own features, so no single code carries information
about the other objects in the event, such as their relative angles or the
invariant mass of a pair of leptons. These relations, which carry much of the
physics, can be learned by downstream models such as the transformer used here, whose self-attention
mechanism connects every object in the sequence with every other. This sequence serves as the common input for supervised or self-supervised pre-training and for downstream physics tasks.

Another goal of this work is to go beyond a single experiment's training. The LHC experiments record the same collision processes through different detectors, reconstruction algorithms, and data formats, and models trained on one experiment do not necessarily transfer to another. 
A foundation model trained \emph{jointly} on data from multiple experiments
could, in principle, learn detector-independent representations of the
underlying physics, but this is difficult while each experiment's data live in
mutually incompatible formats.
TREASURE is developing a common end-to-end interface to address this.
The event-tokenization procedure presented here is designed to be experiment-agnostic. It defines a common schema so that datasets from different detectors can be combined into a single training corpus. Converters are implemented for ATLAS and CMS, while extensions to other experiments remain future work.

This paper makes four contributions. First, we describe an end-to-end event-tokenization procedure that converts LHC data from
experiment-native formats into flat HDF5 arrays with a two-layer,
experiment-agnostic schema, and from there into tokenized Apache Parquet
files ready for transformer training (Section~\ref{sec:pipeline}). The
procedure is demonstrated on ATLAS Open Data \cite{atlasopendata} in its
PHYSLITE format and CMS Open Data in NanoAOD format~\cite{cmsopendata,Amram_2025}. Second, we introduce an event-level tokenization scheme that uses
object-specific RVQ-VAEs to represent ATLAS and CMS events as typed
sequences
(Section~\ref{sec:tokenization}). 
Third, we pre-train an event transformer on ATLAS collision data with masked
event modelling (Section~\ref{sec:event-model}) and demonstrate its performance on
$\hzz$ classification, comparing the pre-trained and fine-tuned model with the
same model trained from scratch and with a continuous-input reference
(Section~\ref{sec:benchmark}). Fourth, we transfer the pre-trained ATLAS
transformer to CMS simulation and compare it with the same model trained from
scratch (Section~\ref{sec:cms}). We conclude with a discussion of the results
and of the path towards joint cross-experiment training
(Section~\ref{sec:outlook}).

%% file: datapipeline.tex
\section{Event-level data pipeline}
\label{sec:pipeline}

\begin{figure}[h]
\centering
\includegraphics[width=0.9\linewidth]{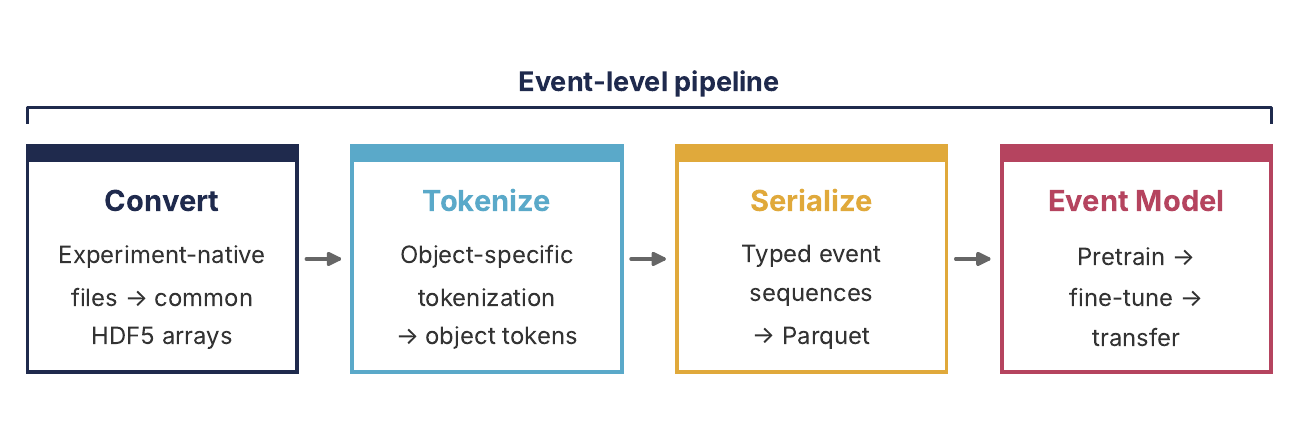}
\caption{The event-level pipeline used in this study. Experiment-native files
are converted to common HDF5 arrays, objects are mapped to discrete codes by
object-specific tokenizers, the codes are serialized into typed event
sequences stored as Parquet files, and these sequences are used to pre-train,
fine-tune, and transfer the event model.}
\label{fig:pipeline}
\end{figure}

The studies presented in this
paper follow the pipeline shown  in Figure~\ref{fig:pipeline}, which
takes collider data through four stages: \emph{convert}, \emph{tokenize},
\emph{serialize}, and \emph{event model}. Each stage produces a
self-describing artifact that can be inspected, versioned, and reused
independently of the stages downstream of it.

The schema and code are shared by both experiments. Only the convert stage is experiment-specific, while the subsequent
stages are experiment-agnostic and rely on commonly defined interfaces.

\subsection{Convert: experiment-native files to common HDF5}
\label{sec:h5}

The convert stage is a standalone converter that reads experiment-native
files and writes flat, columnar arrays. For this study, converters were
implemented for the ATLAS Open Data, operating on
DAOD\_PHYSLITE~\cite{schaarschmidt2024physlite}, and for the CMS Open  Data, operating on
NanoAODv9~\cite{cmsnanoaod}. The ATLAS study uses the 2015--2016 Open Data
release and associated simulation at $\sqrt{s}=13$~TeV, corresponding to an
integrated luminosity of 36~fb$^{-1}$~\cite{atlasopendata,atlasopendata2015,atlasopendata2016,atlasopendataHiggsMC,atlasopendataEWMC}. The CMS study
uses 2016 ultra-legacy NanoAODv9 simulation from the CERN Open Data
portal~\cite{cmsopendata, Amram_2025,cms_DYJetsToLL_UL16,cms_TTTo2L2Nu_UL16,cms_TTToSemiLeptonic_UL16,cms_GluGluHToTauTau_UL16,cms_QCDEMEnriched_UL16,cms_DiPhotonJetsBox_UL16}. For both experiments, the extracted
objects are jets, electrons, muons, photons, and taus. Tracks are also extracted for ATLAS, which provide complementary information compared to the other objects. These are omitted for the CMS dataset, as they are not necessary to demonstrate the application of an experiment-agnostic pipeline. In both experiments, missing transverse momentum enters
the event sequence as an event-level quantity.

The converter output is organized in two layers. A common layer holds
quantities that are defined identically across experiments, such as object
kinematics and charge, and event-level
quantities such as the missing transverse momentum and the number of reconstructed vertices, together with flags
identifying the experiment and whether the event is simulated. Units and conventions are fixed across experiments in the common layer. An experiment-specific layer
retains quantities with no exact counterpart elsewhere, such as
identification working points and flavour-tagging outputs. Every file also
carries provenance metadata, such as source, format and software versions, and
selection thresholds, so that datasets produced independently can be
validated and combined.

Table~\ref{tab:selection} summarizes the object selection applied by the two
converters in this study. Both follow loose, analysis-style preselections,
with the ATLAS selection modeled on the $\hzz$ analysis. Kinematic thresholds
are similar but not identical across the two experiments, and identification
criteria are applied at loose working points of each experiment's own
algorithms. In both converters, objects are ordered by decreasing $\pt$ and
at most 20 objects per type are kept. In ATLAS, events are rejected if any
jet fails the loose jet-cleaning criteria, while in CMS, simulated events are
required to pass the standard event-cleaning filters.

\begin{table}[H]
\centering
\caption{\label{tab:selection} \noindent\hangindent=0pt\hangafter=0 Object selection applied by the ATLAS and CMS
converters: minimum transverse momentum $\pt$, maximum pseudorapidity
$|\eta|$, and identification quality. 
Tracks are only
available for ATLAS, where at most 50 are kept per event.}
%Photons and taus in the calorimeter transition region $1.37<|\eta|<1.52$ are excluded. }
\begin{tabular}{@{}lccccl}
\br
 & \multicolumn{2}{c}{Min.\ $\pt$ [GeV]} & \multicolumn{2}{c}{Max.\ $|\eta|$} & \\
Object & ATLAS & CMS & ATLAS & CMS & Identification \\
\mr
Electrons & 10   & 10  & 2.47 & 2.47 & Loose \\
Muons     & 10   & 10  & 2.5  & 2.4  & Loose \\
Photons   & 15  & 15  & 2.37 & 2.37 & Loose \\
Taus      & 20  & 20  & 2.5  & 2.5  & Loose \\
Jets      & 20  & 20  & 4.5  & 4.5  & Pile-up rejection / tight \\
Tracks    & 0.5 & --- & 2.5  & ---  & Vertex-compatible \\
\br
\end{tabular}
\end{table}

% The ATLAS converter described below, operating on
% DAOD\_PHYSLITE~\cite{elmsheuser2020physlite}, is the first instantiation. The study uses the ATLAS
% 2015--2016 Open Data release and associated simulation at
% $\sqrt{s}=13$~TeV, corresponding to an integrated luminosity of
% $36~\mathrm{fb}^{-1}$~\cite{atlasopendata}. Tokenizer training uses a mixed
% sample comprising 68.5 million events: 40.8 million collision-data events
% and 27.7 million simulated events, containing 329 million reconstructed
% objects. Masked-event pre-training uses a sample of 200 million
% collision-data events, without simulation. The available collections are
% jets, electrons, muons, photons, taus, tracks, and missing transvese momentum.

%  \papertodo{Confirm the final production counts and which  events are used for tokenizer training.}

\subsection{Tokenize: object-specific tokenization}

In the tokenize stage, the reconstructed objects are passed through the fitted preprocessing transform and the corresponding object-specific RVQ-VAE, trained using the HEPTokens library~\cite{heptokens}, following the approach used in Refs.~\cite{kakati2026prompting,krupa2026precision}.
Each jet, electron, muon, photon, tau, or track is represented by four discrete
codes, one from each residual quantization stage. Event-level quantities are
handled separately, as described in Section~\ref{sec:sequence}.

The ATLAS tokenizers were trained on a mixed sample of 68.5 million events, 40.8 million collision-data and 27.7 million simulated events, containing
329 million reconstructed objects across the six object types. The CMS tokenizers were trained only on
simulated NanoAOD events from six CMS Open Data records. After event-quality filtering,
5.90 million events were assigned to training, supplying 28.59 million
selected objects across the five tokenizers. The tokenizer architecture,
configuration, and reconstruction checks are described in
Section~\ref{sec:tokenization}.

\subsection{Serialize: typed event sequences}
\label{sec:sequence}

After tokenization, every event is serialized into a single typed sequence, which is 
illustrated here for an event containing electrons, a muon, and jets (omitting separators for empty collections),
\begin{equation}
[\mathtt{CLS}]\;[\mathtt{event\_ctx}]\;[e_1][e_2]\;[\mathtt{SEP}]\;
[\mu_1]\;[\mathtt{SEP}]\;[j_1][j_2][j_3]\;[\mathtt{SEP}],
\end{equation}
where $[\mathtt{CLS}]$ is a learnable classification token and
$[\mathtt{event\_ctx}]$  denotes the event-level information supplied to
the transformer in both experiments, including missing transverse momentum
and number of reconstructed vertices, and $[\mathtt{SEP}]$ tokens delimit the object
collections, including empty ones.  Each object entry contains its four residual codes and
occupies one transformer position. Vertex coordinates and the experiment
and simulation flags are stored in the schema but are not used as context
inputs. 

The collections are ordered as electrons, muons, taus, photons, and jets,
followed by tracks for ATLAS. The exporter preserves the order of valid
objects within each input collection, truncates the sequence at its
configured maximum length of 256 positions, and pads shorter sequences.
The resulting sequences are written to Apache Parquet files.

The input representation of each position is the sum of three learned
embeddings. For object $i$, we concatenate its four 64-dimensional code embeddings:
\begin{equation}
\mathbf{h}^{(0)}_i =
\mathrm{concat}\bigl(
E_{\mathrm{tok}}(c_{i,1}),\ldots,E_{\mathrm{tok}}(c_{i,4})
\bigr)
+ E_{\mathrm{type}}(t_i) + E_{\mathrm{pos}}(i),
\end{equation}
where $t_i$ is the object type. Each object therefore occupies a single
transformer position with a 256-dimensional representation.
The transformer learns that a given position is, say, a jet from a
dedicated type-embedding table.

Although each object is tokenized \emph{independently}---the electron RVQ-VAE
has no knowledge of the jets in the same event, and no pairwise quantities
such as $\Delta\varphi$, $\Delta R$, or invariant masses are computed at
tokenization time---the full self-attention of the event transformer sees
all objects simultaneously.
In each self-attention layer, every position computes a learned, weighted
combination of the representations at all other positions, with weights that
depend on the content of both. Relations between objects, such as the opening
angle or invariant mass of a lepton pair, can therefore be formed inside the
model even though no pairwise quantity is ever tokenized.

\subsection{Event model: pre-training, fine-tuning, and transfer}
The Parquet files are the input to the event transformer training described in
Section~\ref{sec:event-model}. The same stored representation is used for
masked pre-training and for downstream tasks, independently of the model
head. In this study, masked-event pre-training uses $\sim$200 million ATLAS
collision-data events (Section~\ref{sec:event-model}). The ATLAS-pretrained
encoder is fine-tuned separately on the $\hzz$ benchmarks in ATLAS
simulation (Section~\ref{sec:benchmark}) and CMS simulation
(Section~\ref{sec:cms}).

%% file: eventleveltokenization.tex
\section{Event-level tokenization}
\label{sec:tokenization}
As motivated in Section~\ref{sec:Treasure-project}, we train a separate tokenizer per object type,
each with its own set of four codebooks, and rely on the type embedding of
Section~\ref{sec:sequence} to identify the provenance of each token. This choice also allows the vocabulary to be sized to the
statistics and intrinsic dimensionality of each object population.

\subsection{The residual VQ-VAE tokenizer}
\label{sec:vqvae-formulation}

We train a separate tokenizer for each reconstructed object type, using a vector-quantized variational autoencoder ~\cite{vandenoord2017vqvae,
golling2024mpm} with residual vector quantization~\cite{zeghidour2021rvq,
heptokens} (RVQ-VAE). The encoder and decoder are multilayer perceptrons
with three hidden layers of 256, 512, and 1024 units. Each hidden layer is
followed by layer normalization and a ReLU activation, and the output layer
is linear. For an object with $d_x$ input features,
the encoder maps the preprocessed feature vector $x\in\mathbb{R}^{d_x}$
to a latent vector of dimension $d_c$,
\begin{equation}
z=f_{\mathrm{enc}}(x).
\end{equation}
The inputs and their preprocessing are described in
Section~\ref{sec:tokenizer-inputs}.

The first quantization stage approximates $z$ by the nearest vector in
its codebook. The second stage encodes the difference between $z$ and this
first approximation. The procedure is repeated for a total of four stages,
each with its own codebook of $K$ vectors. Starting from $r_0=z$, stage
$s$ selects the codebook entry $e_{s,k_s}$ nearest to the current residual
and subtracts it to obtain the residual for the next stage:
\begin{equation}
k_s=\mathop{\mathrm{argmin}}_{1\leq k\leq K}
    \left\|r_{s-1}-e_{s,k}\right\|_2, \qquad
r_s=r_{s-1}-e_{s,k_s}, \qquad s=1,\ldots,4.
\end{equation}
The ordered indices $(k_1,k_2,k_3,k_4)$ are the four discrete codes
representing the object. To reconstruct its features, the decoder takes
the sum of the four selected vectors as input:
\begin{equation}
\hat{x}=f_{\mathrm{dec}}\!\left(\sum_{s=1}^{4}e_{s,k_s}\right).
\end{equation}

The training loss is the unweighted mean absolute reconstruction error
in the preprocessed feature space, together with a commitment term:
\begin{equation}
\mathcal{L}_{\mathrm{tok}}
=\mathcal{L}_{\mathrm{rec}}+\mathcal{L}_{\mathrm{commit}}, \qquad
\mathcal{L}_{\mathrm{rec}}
=\frac{1}{N_{\mathrm{valid}}d_x}
 \sum_{i,a}\left|\hat{x}_{i,a}-x_{i,a}\right|.
\end{equation}
Here $i$ runs over the $N_{\mathrm{valid}}$ valid objects in the batch and
$a$ over their features. The commitment term penalizes the difference
between the input to each stage and its selected codebook vector, averaged
over the four stages. A straight-through estimator passes the reconstruction
gradient to the encoder. The codebook entries are updated by an exponential
moving average of the residual vectors assigned to them, with a decay of
$0.8$.

We chose a common latent dimension of $d_c=16$ to give each tokenizer
the flexibility to represent both kinematics and object-specific features while keeping the number of bits per object fixed. For jets in both
experiments and for ATLAS tracks, each of the four codebooks contains
$K=16{,}384$ entries. For electrons, muons, photons, and taus, each
codebook contains $K=8{,}192$ entries. For $D$ original 32-bit features and four codes from codebooks of size $K$, the nominal compression factor is $32D/(4\log_2 K)$, ranging from 3.7 to 8.0 for ATLAS and from 4.3 to 5.1 for CMS.

\subsection{Inputs and preprocessing}
%\label{sec:preprocessing}
\label{sec:tokenizer-inputs}

The object-specific RVQ-VAEs described in Section~\ref{sec:vqvae-formulation}
are trained for jets, electrons, muons, photons, taus, and tracks. Each tokenizer
receives the features defined for its object type, as summarized in
Table~\ref{tab:object-features}.
% The feature names and reconstruction checks are given in \ref{app:object-reconstruction}.
% \papertodo{Complete the ordered input definitions, units, transformations,
% and missing-value treatment in the supporting material.}

% \begin{table}[h]
% \centering
% \caption{\label{tab:inputs}Input features of the object tokenizers. All
% objects use $\pt$, $\eta$ and $\varphi$; electrons, muons and taus also use
% the charge.}
%  \label{tab:object-features}
% \begin{tabular}{@{}p{0.11\textwidth}p{0.38\textwidth}p{0.38\textwidth}}
% \br
% Object & ATLAS & CMS \\
% \mr
% Jets & mass, track multiplicity, quark/gluon and flavour-tagging (DL1d, GN2) outputs
%      & mass, constituent multiplicity, DeepJet flavour scores \\
% Electrons & likelihood ID working points, track and calorimeter isolation (GeV)
%           & MVA ID score, cut-based ID, two relative isolations \\
% Muons & track and calorimeter isolation (GeV)
%       & medium and tight ID, two relative isolations \\
% Photons & tight ID, track and calorimeter isolation (GeV)
%         & cut-based ID, MVA ID, two relative isolations \\
% Taus & decay mode, RNN jet and electron scores
%      & decay mode, DeepTau vs.\ jet score, vs.\ $e$ and vs.\ $\mu$ working points \\
% Tracks & impact parameters, $q/p$, fit quality & --- \\
% \br
% \end{tabular}

% \end{table}

\begin{table}[h]
\centering
\caption{\label{tab:inputs}\label{tab:object-features}Input features and
mean multiplicities in the ATLAS and CMS tokenizer training samples.
$D$ is the number of original features per object, and $\langle N\rangle$
is the mean number of selected objects of that type per training event,
including events with none. All objects use $\pt$, $\eta$, and $\varphi$;
electrons, muons, and taus also use charge. The remaining features are
listed below. }
\setlength{\tabcolsep}{4pt}
\begin{tabular}{@{}lrrp{0.22\linewidth}@{\quad}rrp{0.22\linewidth}@{}}
\br
 & \multicolumn{3}{c}{ATLAS} & \multicolumn{3}{c}{CMS} \\
Object & $D$ & $\langle N\rangle$ & Additional features
       & $D$ & $\langle N\rangle$ & Additional features \\
\mr
Jets      & 14 & 3.723 & Mass, track multiplicity, quark/gluon and flavour tags
          &  9 & 3.820 & Mass, constituent multiplicity, flavour tags \\
Electrons &  8 & 0.178 & ID, isolation
          &  8 & 0.465 & ID, isolation \\
Muons     &  6 & 0.281 & Isolation
          &  8 & 0.516 & ID, isolation \\
Photons   &  7 & 0.276 & ID, isolation
          &  7 & 0.079 & ID, isolation \\
Taus      &  7 & 0.349 & Decay mode, ID scores
          &  8 & 0.631 & Decay mode, ID scores \\
Tracks    &  8 & 1.698 & Impact parameters, $q/p$, fit quality
          & --- & --- & --- \\
\br
\end{tabular}
\end{table}

% \begin{table}[H]
% \caption{ Inputs features for each object tokenizer.}
% \label{tab:object-features}
% \centering
% \begin{tabular}{ll}
% \toprule
% Object &  Features \\
% \midrule
% Jets & $\pt$, $\eta$, $\phi$, mass, track multiplicity, tagging outputs \\
% Electrons & $\pt$, $\eta$, $\phi$, charge, identification, isolation \\
% Muons & $\pt$, $\eta$, $\phi$, charge, isolation \\
% Photons & $\pt$, $\eta$, $\phi$, identification, isolation \\
% Taus & $\pt$, $\eta$, $\phi$, charge, decay-mode and tagging outputs \\
% Tracks & $\pt$, $\eta$, $\phi$, impact parameters, fit-quality variables \\
% \bottomrule
% \end{tabular}     
% \end{table}

Each ATLAS tokenizer is trained on valid objects from the mixed simulation and
collision-data sample. Before training, selected non-negative variables with
long tails are transformed as $x\mapsto\log(1+x)$, after which all inputs are
standardized. The transverse momentum $\pt$ is always log-transformed, for
every object type. The additional logarithmic variables are mass,
$n_{\rm trk}$, and the quark/gluon (QG) track multiplicity for jets; the
selected track-isolation variable for electrons and muons;
$p_{\mathrm{T}}$-cone isolation for photons; and $\chi^2$ for tracks. Taus have
no logarithmic variables other than $\pt$. The preprocessing transform for each
object type is fitted on at most one million valid objects and is stored with
the tokenizer configuration. The same transform is used when creating event
tokens, and its inverse is applied before reconstruction results are expressed
in physical units.

The CMS tokenizers are trained on valid objects from simulated events.
Before training, $\pt$, jet mass, jet constituent multiplicity and
relative isolation variables are transformed as $x\mapsto\log(1+x)$. The resulting inputs are standardized using statistics fitted on at most one million training objects per object type.

\subsection{Object-level reconstruction}
\label{sec:tokenizer-reconstruction}

\begin{figure}[H]
\centering
\includegraphics[width=\textwidth]{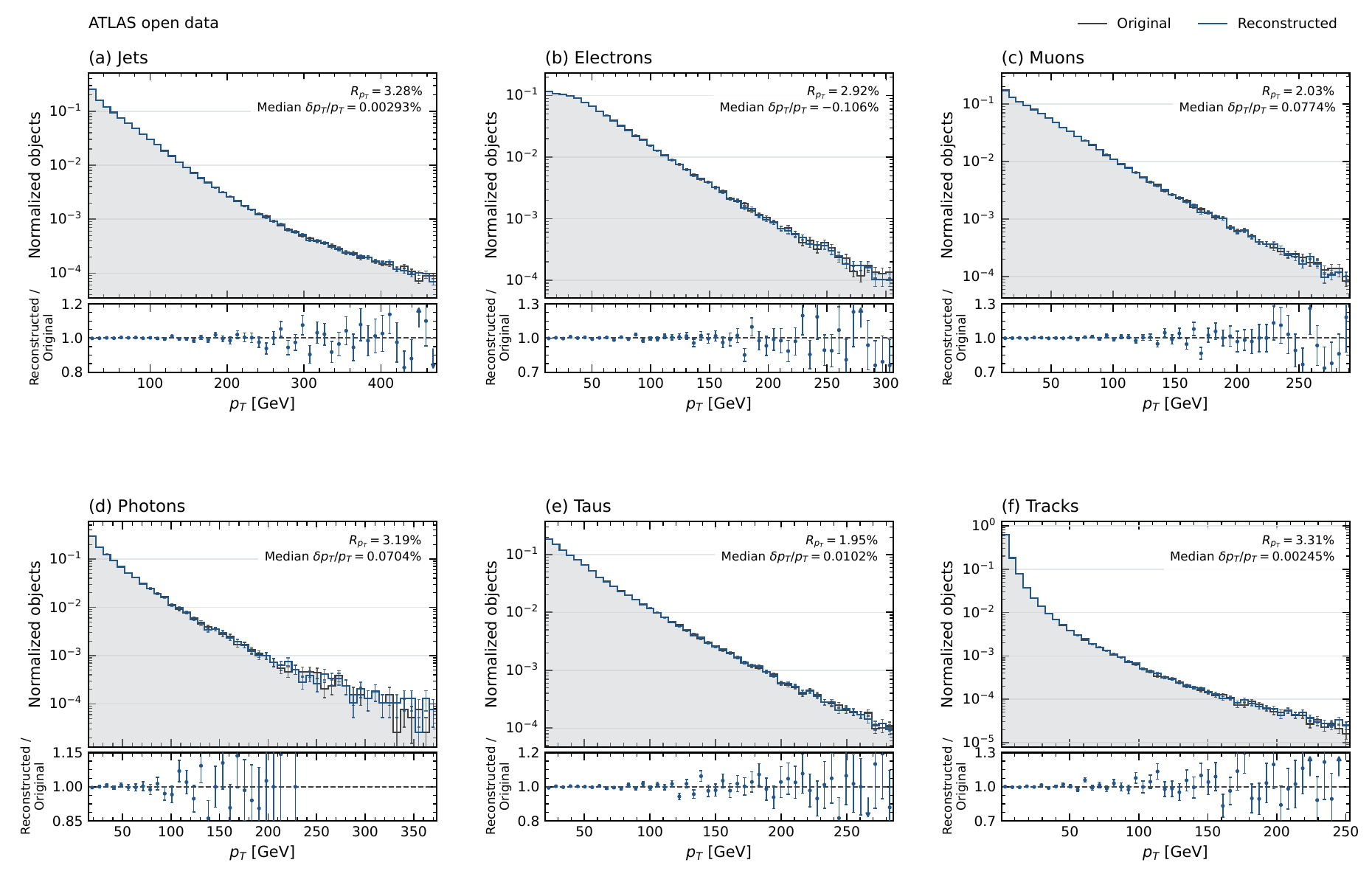}
\caption{Original and reconstructed $\pt$ distributions for the
object-specific RVQ-VAEs using the ATLAS open data.
$R_{\pt}=\mathrm{IQR}(r)/\mathrm{median}(r)$ is given as a percentage,
with $r=\pt^{\mathrm{reconstructed}}/\pt^{\mathrm{original}}$.
Error bars in the ratio panel show the statistical uncertainty from the
finite number of events in each bin.}
\label{fig:vqvae-reconstruction}
\end{figure}

We compare the original object features with those reconstructed from their
RVQ-VAE codes to assess the information preserved by tokenization.
Figure~\ref{fig:vqvae-reconstruction} shows the original and reconstructed
$\pt$ distributions for the six ATLAS object types in simulation. The lower
panels show the ratio of reconstructed to original bin counts, using the
same objects and bin edges. The broad distribution shapes are reproduced,
although localized excesses and deficits remain, particularly in sparsely
populated tails.

\begin{figure}[H]
\centering
\includegraphics[width=\textwidth]{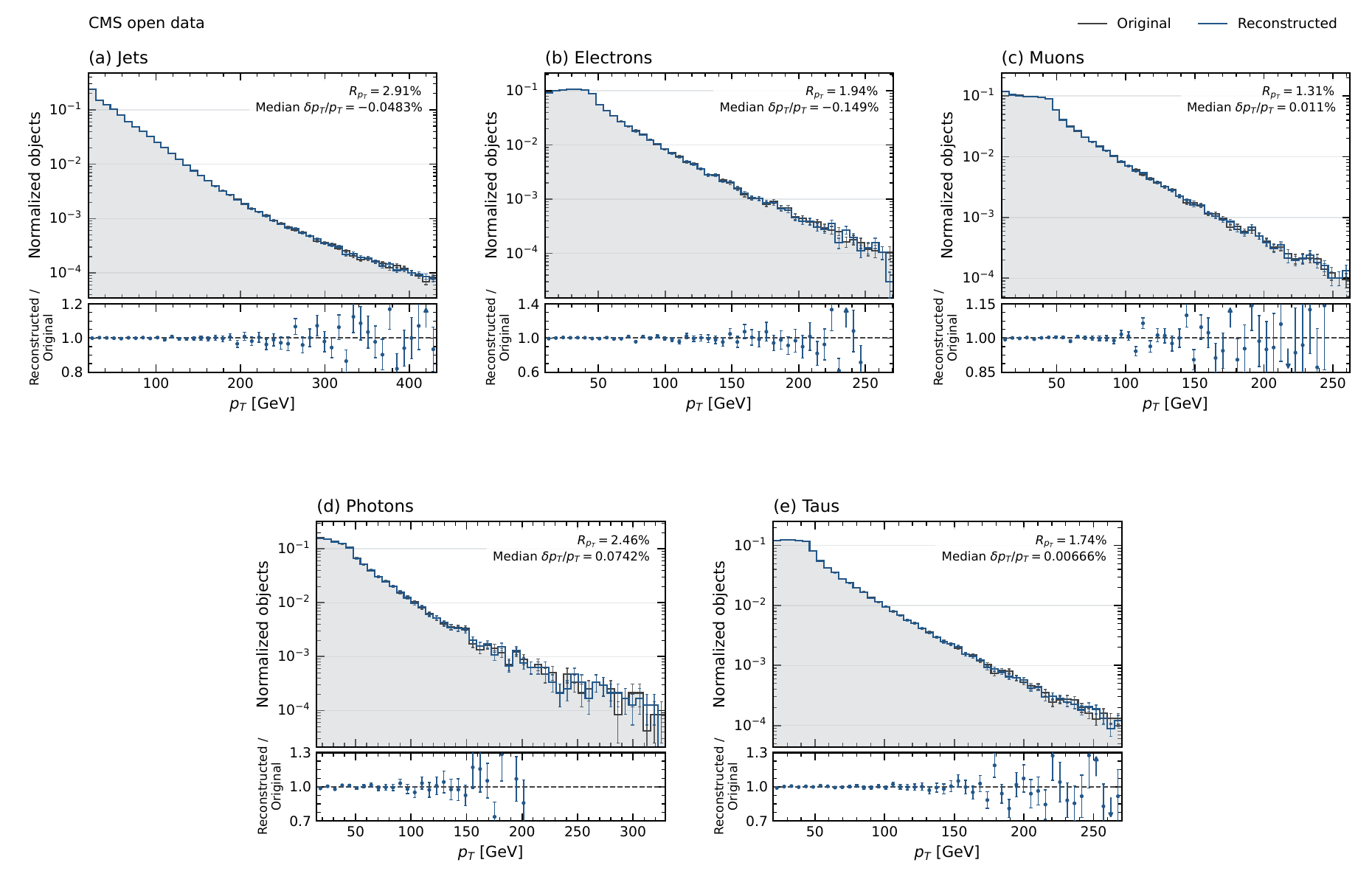}
\caption{Original and reconstructed $\pt$ distributions for the
object-specific RVQ-VAEs using the CMS open data.
$R_{\pt}=\mathrm{IQR}(r)/\mathrm{median}(r)$ is given as a percentage,
with $r=\pt^{\mathrm{reconstructed}}/\pt^{\mathrm{original}}$.
Error bars in the ratio panel show the statistical uncertainty from the
finite number of events in each bin.}
\label{fig:cms-vqvae-reconstruction}
\end{figure}

Figure~\ref{fig:cms-vqvae-reconstruction} shows the corresponding
$\pt$ distributions for the five CMS object types in simulation.
The same binning prescription is used, with edges determined separately
for each sample.

% To quantify the reconstruction for individual objects, we evaluate the
% ratio $r_{\pt}=\pt^{\mathrm{reconstructed}}/\pt^{\mathrm{original}}$
% in bins of original $\pt$, using
% \begin{equation}
% R_{\pt}=\frac{\mathrm{IQR}(r_{\pt})}{\mathrm{median}(r_{\pt})}.
% \label{eq:vqvae-pt-metric}
% \end{equation}
% Here IQR is the difference between the 75th and 25th percentiles.
% Figure~\ref{fig:vqvae-pt-summary} summarizes this metric for all six object
% types, separately in simulation and collision data. Since the same tokenizers
% are applied to both samples, this comparison checks whether tokenization
% introduces a similar reconstruction spread in data and simulation. This is
% important for pre-training on a mixed sample and for the eventual application
% of models developed with simulation to collision data. Across the object types
% the integrated evaluation samples, $R_{\pt}$ ranges from $27.5\%$ to $36.9\%$
% in simulation and from $22.4\%$ to $37.9\%$ in collision data. These are
% full-sample widths, not the binned values planned for
% figure~\ref{fig:vqvae-pt-summary}. The per-object values and residual
% summaries are listed in table~\ref{tab:reconstruction-summary}.
% Distributions and bin-count ratios for all ATLAS features in simulation
% and collision data are given in appendix~\ref{app:object-reconstruction}.
% The corresponding CMS simulation plots are given in
% appendix~\ref{app:cms-object-reconstruction}.
The annotations in Figure~\ref{fig:vqvae-reconstruction} and in Figure~\ref{fig:cms-vqvae-reconstruction} give the integrated
ratio width $R_{\pt}=\mathrm{IQR}(r)/\mathrm{median}(r)$, where
$r=\pt^{\mathrm{reconstructed}}/\pt^{\mathrm{original}}$, and the median
relative residual $\mathrm{median}(r-1)$, both expressed as percentages.
IQR is the difference between the 75th and 25th percentiles, while $R_{\pt}$ can be interpreted as the relative $\pt$ resolution introduced by the tokenizer that is added in quadrature to the intrinsic resolution of the variable. 

Across the six ATLAS object types, $R_{\pt}$ ranges from 1.95\% to
3.31\%, compared with 1.31\% to 2.91\% across the five CMS object types.
The CMS widths are smaller for all five object types common to the two
experiments, including taus (1.74\% for CMS and 1.95\% for ATLAS). Across all ATLAS and CMS object tokenizers, 1--2\% of codebook entries were used at the first residual stage, compared with 20--98\% at the fourth.
Both evaluations use simulation; collision data are included only in the
ATLAS tokenizer training. The widths therefore characterize the tokenizers
on their respective samples rather than the intrinsic detector resolutions.
\ref{app:q4-reconstruction} gives the corresponding $\eta$ and
$\varphi$ distributions and the reconstruction plots for object-specific
features.

%% file: eventmodel.tex
\subsection{Event transformer}

The event sequences introduced in Section~\ref{sec:sequence} are processed by an encoder-only transformer. Each of the four residual codes produced
by the RVQ-VAE is mapped to a learned 64-dimensional embedding. The four
embeddings are concatenated to form a 256-dimensional representation for
each object. Learned type and position embeddings are added to these
representations. The sequence is passed through four self-attention layers
with eight heads each and a feed-forward width of 1024. The maximum sequence length is 256 positions,
including the classification token, event context, and separators. Padded positions are excluded from attention by a mask.
As described in Section~\ref{sec:sequence}, self-attention lets every object attend to all other unmasked positions, including the event context, and the output at the [CLS] position serves as the learned event-level representation for downstream classification.
% At each self-attention layer, every object position can combine information from all other unmasked positions in the event, including objects of different types and the event context. The attention weights depend on the input event, allowing the model to learn which combinations of objects are useful for predicting a masked token or identifying a physics process. The resulting object representations therefore contain information about the surrounding event, while the classification token provides a learned event-level representation for downstream classification.

% The output at the [CLS] position provides an event-level representation, while outputs at object positions provide contextualized object representations. The pretrained backbone is transferred to downstream tasks, replacing the pretraining prediction head with a task-specific classification head.

\subsection{Masked event modelling}
Following the masked-prediction approach of BERT~\cite{devlin2019bert}, which has
previously been used in masked particle modelling of jet constituents~\cite{golling2024mpm}, the
backbone is pre-trained by \emph{masked event modelling}, an extension of masked particle modelling to the set of reconstructed
objects in each event:
each eligible position is independently masked with probability
0.15 and replaced by a learned $[\mathtt{MASK}]$ embedding. Object and
event-context positions can be masked; classification tokens, separators,
and padding are excluded. Type and position embeddings are kept.

A shared output head predicts the four original codes of a masked object
in parallel. For each prediction, a learned embedding identifying the
residual stage is added to the transformer output at that position. Each
prediction uses the full ATLAS vocabulary of 262,660 entries. The
cross-entropy loss is averaged over all non-padding target codes at the
masked positions, including the single code of each masked event-context
position.

% A shared output head predicts the original token over the full vocabulary
% of 98,820 entries, using cross-entropy loss averaged over masked positions.
% Predicting masked entries from the remaining event context encourages the
% model to learn the correlations described in Section~\ref{sec:sequence}.

The pre-training dataset contains 195M training and
20M validation collision-data events. We pre-trained the model three
times with different random seeds. Each run lasted 10 epochs, with a global
batch size of approximately 3,580 events and about 541,000 optimizer updates
in total. Optimization used AdamW with learning
rate $10^{-4}$ and weight decay $10^{-2}$, with one epoch of warm-up
followed by cosine decay to $10^{-6}$. Validation was limited to 500 batches
per epoch. In all three runs, the masked validation loss fell from about
7.50 after the first epoch to 6.48 after the tenth. It decreased by less
than 0.004 between the final two epochs in each run, indicating that the
loss had largely levelled off under this training schedule.

\subsection{Fine-tuning}
For a downstream task, a classification head is attached to the
$[\mathtt{CLS}]$ output, and the backbone and head are trained together on
labeled simulation with a binary cross-entropy loss. Fine-tuning starts
from the pre-trained weights rather than from random initialization, so the
event representation learned from unlabeled data is adapted to the task
instead of being learned from scratch. As for language models, pre-training
is expensive but performed once, while fine-tuning is comparatively cheap
and performed for each task.

\subsection{Continuous-input reference}
As a reference, the same backbone is also trained on continuous inputs: the
preprocessed object features of Section~\ref{sec:tokenizer-inputs} are
linearly projected to the embedding dimension in place of the token
embedding $E_{\mathrm{tok}}$. Pre-training uses the same collision-data events as in the tokenized training.
Each object or event-context position is selected for masking with probability
0.15. At each selected position, a learned mask embedding replaces the full
projected feature vector, while the type and position embeddings are kept.
From the remaining event information, a linear regression head for each object
type predicts the original preprocessed features of each masked object. A
separate linear head predicts each masked event-context quantity. The loss is
the mean squared error over the valid features at each masked position,
averaged over masked positions. This reference keeps all object-level
information and therefore indicates how much discriminating power is lost
by tokenization.

\section{Benchmark and results}
\label{sec:benchmark}

\subsection{Benchmark design}
Reconstruction error is not the only important figure of merit for a tokenizer. We therefore
benchmark the representation on a downstream task whose answer is known:
the separation of the Higgs-boson decay $\hzz$ from its main
Standard-Model background, the non-resonant $ZZ^{*}$ continuum, in the
four-lepton final state.  The four-lepton channel is a stringent test of
event-level tokenization: the discriminating information lies in the
correlations among the lepton four-momenta (the $Z$ and Higgs invariant
masses), which, by construction, no individual token contains. The task
can only be solved if the tokens preserve the lepton kinematics with
sufficient fidelity for the event transformer to reassemble the resonance
structure through attention. This benchmark primarily tests the lepton
tokenizers; the jet, photon, tau and track tokenizers are validated here
only through object-level reconstruction (Section~\ref{sec:tokenizer-reconstruction}).

Signal events are simulated gluon-fusion $\hzz$ decays and background
events are simulated continuum $ZZ^{*}\to4\ell$ production, both from
the ATLAS 2015--2016 open-data release~\cite{atlasopendata}. Events are
required to contain at least four reconstructed leptons, counting electrons
and muons together, passing the ATLAS object selections in
Table~\ref{tab:selection}. No lepton-pairing or invariant-mass requirement
is applied.

The selected events keep their original training, validation, and test
assignments. The training set contains 236,209 signal and 7,642 background
events, the validation set contains 50,773 signal and 1,665 background
events, and the test set contains 50,518 signal and 1,730 background events.
During training, each class is weighted inversely to its frequency in the
training set. Downstream training runs for 10 epochs, with the checkpoint
of highest validation AUC selected for evaluation.

\subsection{Results}
\label{sec:results}
We compare four models trained on the same labeled ATLAS sample, all using
the same transformer backbone and classification head:
the tokenized model trained from scratch on the labeled sample, the same
model initialized from masked pre-training and then fine-tuned, and the
continuous-input reference trained under the same two conditions.
The tokenizers are fixed in both tokenized runs. The results are summarized
in Table~\ref{tab:tokenizers}.

\begin{table}[H]
\centering
\caption{\label{tab:tokenizers}\auc{} on the ATLAS $\hzz$ test sample.
For both fine-tuned models, the reported value is the mean over three
pre-training runs. All quoted uncertainties are statistical and are
estimated by resampling the test events.}
\begin{tabular}{@{}llr}
\br
Representation & Training & Test \auc \\
\mr
RVQ-VAE tokens   & From scratch                & $0.863\pm0.005$ \\
RVQ-VAE tokens   & Pre-trained and fine-tuned  & $0.980\pm0.002$ \\
Continuous input & From scratch  & $0.974\pm0.002$\\
Continuous input & Pre-trained and fine-tuned  & $0.992\pm0.001$ \\
\br
\end{tabular}
\end{table} 

\begin{figure}[H]
\centering
\includegraphics[width=0.75\textwidth]{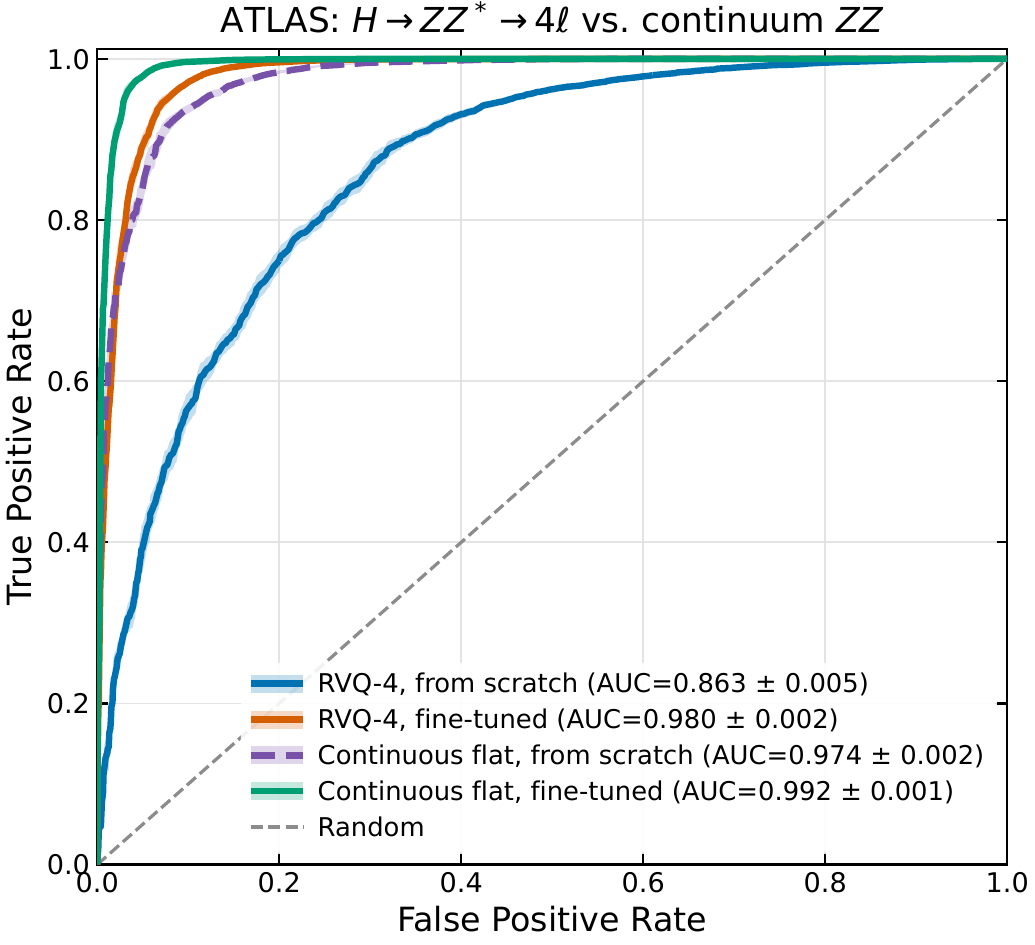}
\caption{ROC curves on the ATLAS $\hzz$ test sample for the tokenized and
continuous-input models, each trained from scratch or fine-tuned after
masked pre-training. The two fine-tuned curves and
their \auc{} values are averaged over three pre-training runs. The shaded
bands and \auc{} uncertainties reflect only the finite test sample.}
\label{fig:roc-pretraining}
\end{figure}

Masked pre-training improves the test \auc{} of the tokenized model from
$0.863\pm0.005$ to $0.980\pm0.002$, and the fine-tuned continuous-input
reference reaches $0.992\pm0.001$. The improvement with
continuous inputs shows that predicting masked object features from the
rest of the event helps the transformer distinguish signal from background
even without discrete token embeddings. Across three downstream training seeds, the standard deviation of the test
\auc{} was 0.002 for the tokenized model in both cases: training from
scratch and fine-tuning from a fixed pre-trained checkpoint.
Figure~\ref{fig:roc-pretraining} shows the corresponding receiver operating
characteristic (ROC) curves, the signal efficiency (true positive rate) $\epsilon_{\mathrm{S}}$
as a function of the background efficiency (false positive rate) $\epsilon_{\mathrm{B}}$,
evaluated on the test sample. Pre-training
increases the signal efficiency of the tokenized model at every background
efficiency, and the fine-tuned continuous-input model achieves the highest signal
efficiency throughout. The two fine-tuned models differ mainly at
background efficiencies below about 0.1.

%% file: cmstransfer.tex
\subsection{Benchmark}
To test whether the event representation learned on one experiment is
useful in another, we repeat the $\hzz$ benchmark in CMS simulation, using
gluon-fusion $\hzz$ as signal and continuum $ZZ^{*}\to4\ell$ production as
background. As in the ATLAS benchmark, events are required to contain at
least four reconstructed leptons, counting electrons and muons together,
here passing the CMS object selections in Table~\ref{tab:selection}. No
additional leading-lepton threshold, lepton-pairing requirement, or
invariant-mass cut is applied.

The samples are split by input file. The training set contains 78,688
signal and 52,789 background events, the validation set contains 17,577
signal and 10,771 background events, and the test set contains 18,386
signal and 10,842 background events. As in the ATLAS benchmark, inverse
class-frequency weights are used during training, and the test AUC is
computed without event weights.
% (table~\ref{tab:cms-split}).

% \begin{table}[H]
% \caption{\label{tab:cms-split}Number of CMS events in the file-disjoint
% training, validation and test sets of the $\hzz$ transfer benchmark.}
% \begin{indented}
% \item[]\begin{tabular}{@{}lrrr}
% \br
% Split & $\hzz$ & $ZZ\to4\ell$ & Total \\
% \mr
% Training   & 70\,414 & 40\,944 & 111\,358 \\
% Validation & 15\,803 &  8\,382 &  24\,185 \\
% Test       & 16\,483 &  8\,441 &  24\,924 \\
% \br
% \end{tabular}
% \end{indented}
% \end{table}

\subsection{Models}
Because the ATLAS and CMS tokenizers have separate codebooks, a CMS code has no counterpart in the ATLAS vocabulary, and the token
embeddings cannot be reused. We also reinitialize the type and position
embeddings, so that only the event transformer itself, which operates on the
embedded sequence, is transferred.  We compare two
models with identical architecture (four layers, eight heads, embedding
dimension 256) whose inputs are the codes of the five frozen CMS tokenizers.
In the \emph{ATLAS-initialized} model, the four encoder blocks and the final
layer normalization, 3.29 million parameters in total, are copied from the final ATLAS
masked-pretraining checkpoint
(Section~\ref{sec:event-model}); in the \emph{scratch} model they are randomly
initialized. In both, the embeddings and the classification head are newly
initialized, and all parameters are updated during training. Both models are
trained for 10 epochs on the same batches, with batch size 256 and the
AdamW optimizer at a learning rate of $10^{-4}$. As a reference, a
multilayer perceptron is trained on the continuous per-object features of
all five collections, without tokenization or pre-training. All three classifiers also receive the $x$ and $y$ components
of the reconstructed missing transverse momentum and the number of good
primary vertices.

\subsection{Results}
\begin{figure}[H]
\centering
\includegraphics[width=0.75\textwidth]{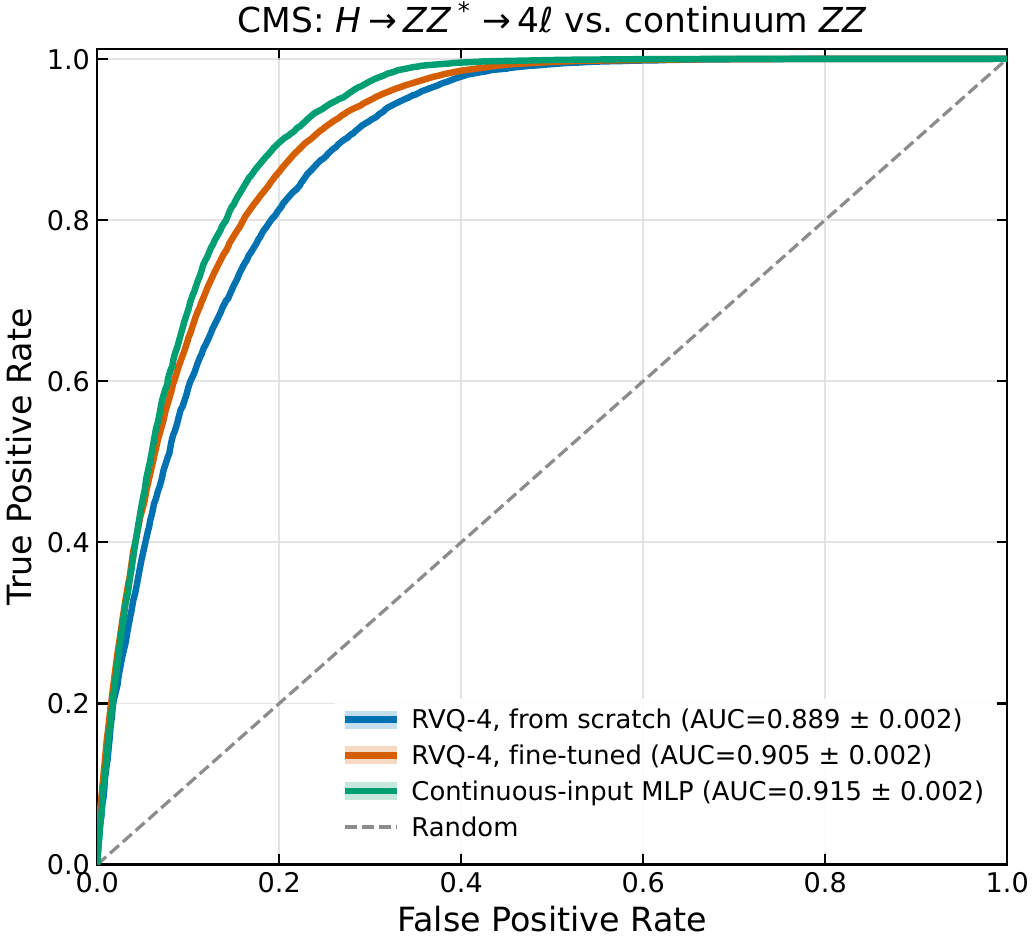}
\caption{ROC curves on the CMS $\hzz$ test sample for the tokenized
model trained from scratch, the tokenized model initialized from ATLAS
pre-training and fine-tuned on CMS, and the continuous-input MLP. Only
the ATLAS-initialized curve and its \auc{} are averaged over three
pre-training runs. The shaded bands and \auc{} uncertainties reflect
only the finite test sample.}
\label{fig:cms-background-rejection}
\end{figure}

Table~\ref{tab:cms-results} summarizes the results on the 29,228 CMS test
events. Initializing the transformer from ATLAS improves the \auc{} from $0.889\pm0.002$ to $0.905\pm0.002$ for the same dataset. Across three downstream training seeds, the standard deviation of the test \auc{} was 0.002 for the tokenized model trained from scratch and 0.004 for the same model fine-tuned from a fixed ATLAS checkpoint. The increases in the signal efficiency
cover most of the background-efficiency range, with the largest difference
at intermediate background efficiencies of about 0.05--0.3.
The continuous-feature MLP reaches $0.915\pm0.002$. Because this reference differs from
the ATLAS one in architecture and is not pre-trained, the gaps to the
tokenized models in the two experiments are not directly comparable.
Figure~\ref{fig:cms-background-rejection} shows the ROC curves for the
three classifiers on the CMS test sample.

\begin{table}[H]
\centering

\caption{\label{tab:cms-results}\auc{} on the CMS $\hzz$ test sample.
Only the ATLAS-initialized result is averaged over three pre-training
runs. All quoted uncertainties are statistical and are estimated by
resampling the test events.}
\begin{tabular}{@{}llr}
\br
Model & Initialization & Test \auc \\
\mr
Tokenized transformer & From scratch  & $0.889\pm0.002$ \\
Tokenized transformer & ATLAS encoder & $0.905\pm0.002$ \\
Continuous-feature MLP & From scratch & $0.915\pm0.002$ \\
\br
\end{tabular}

\end{table}

%% file: q4-reconstruction-appendix.tex
% IOP includes the word Appendix in section numbers; let it fit in the contents.
\addtocontents{toc}{\protect\let\protect\numberline\protect\appendixTocNumber}
\section{Four-stage tokenizer reconstruction}
\label{app:q4-reconstruction}

\newcommand{\recoAngles}[2]{%
  \subsection{#2 Open Data results}
  \begin{figure}[H]
  \centering
  \includegraphics[width=\linewidth,height=0.40\textheight,keepaspectratio]{overview/#1_q4_eta_mc.pdf}\par
  \medskip
  \includegraphics[width=\linewidth,height=0.40\textheight,keepaspectratio]{overview/#1_q4_phi_mc.pdf}
  \caption{Original and reconstructed $\eta$ (top) and $\varphi$ (bottom)
  using the #2 Open Data. Error bars in the ratio panel show the statistical uncertainty from the
finite number of events in each bin.}
  \end{figure}}

\newcommand{\recoObjectPlots}[3]{%
  \clearpage
  \begin{figure}[H]
  \centering
  \includegraphics[width=\linewidth,height=0.25\textheight,keepaspectratio]{kinematics_by_object/#1_q4_kinematics_#3_mc.pdf}\par
  \medskip
  \includegraphics[width=\linewidth,height=0.61\textheight,keepaspectratio]{appendix_by_object/#1_q4_appendix_#3_mc.pdf}
  \caption{Original and reconstructed features of #3 in the #2 Open Data:
  $\pt$, $\eta$, and $\varphi$ (top) and object-specific features (bottom). Error bars in the ratio panel show the statistical uncertainty from the
finite number of events in each bin.}
  \end{figure}}

\graphicspath{{Images/figures/atlas_q4_open_data_stat_20261126/}}
\recoAngles{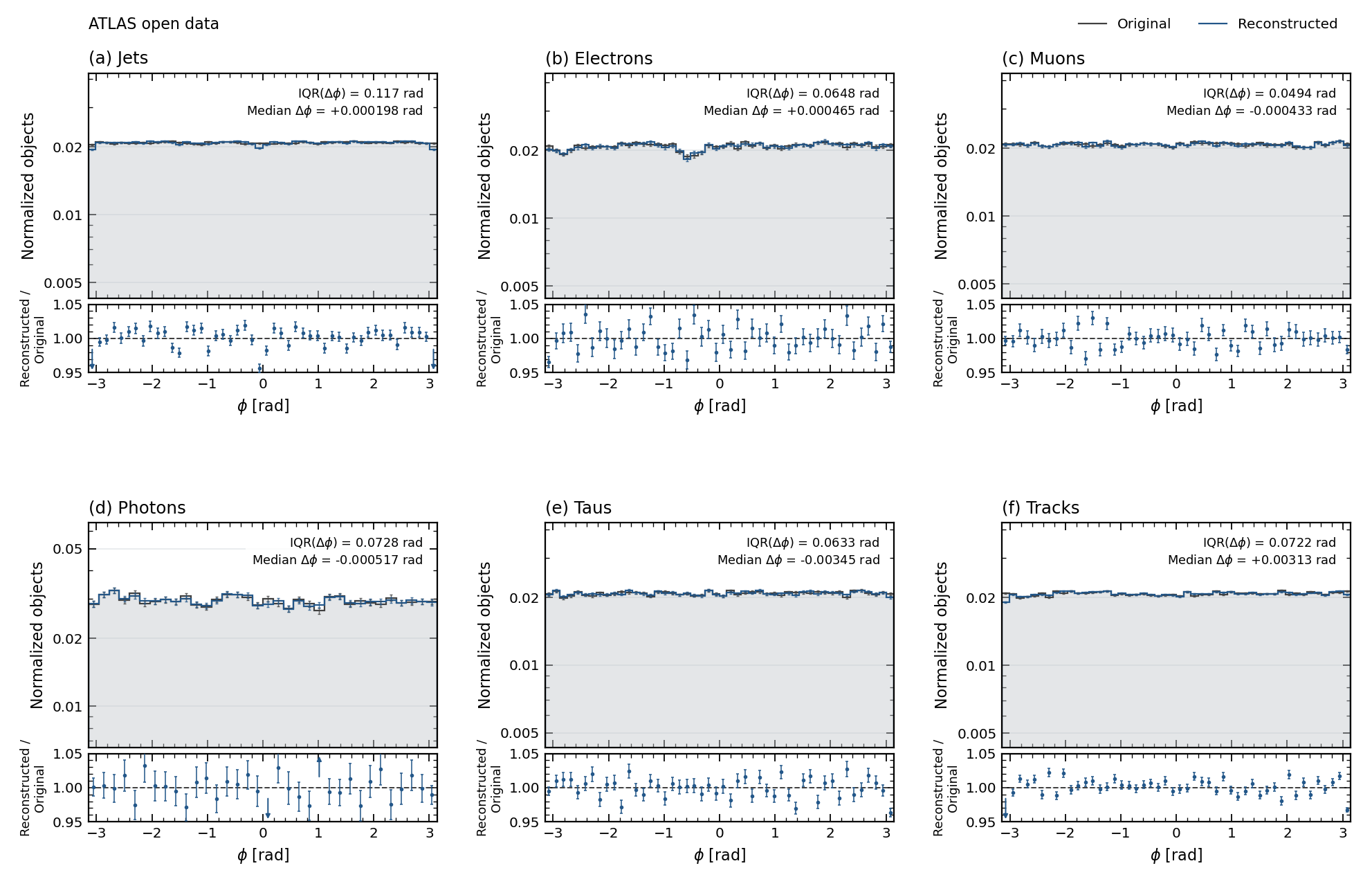}{ATLAS}
\recoObjectPlots{atlas}{ATLAS}{jets}
\recoObjectPlots{atlas}{ATLAS}{electrons}
\recoObjectPlots{atlas}{ATLAS}{muons}
\recoObjectPlots{atlas}{ATLAS}{photons}
\recoObjectPlots{atlas}{ATLAS}{taus}
\recoObjectPlots{atlas}{ATLAS}{tracks}

\clearpage
\graphicspath{{Images/figures/cms_q4_open_data_stat_20261126/}}
\recoAngles{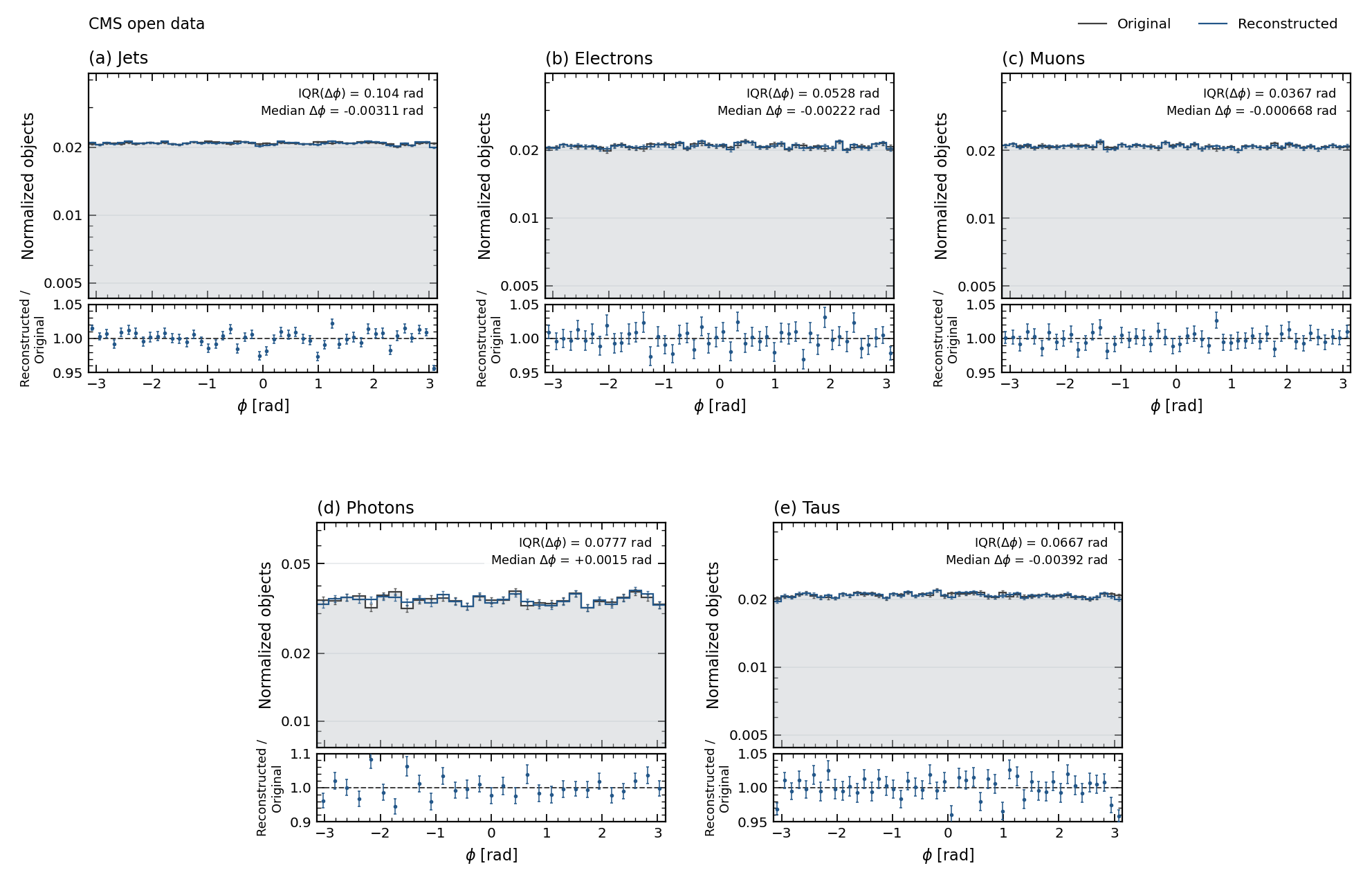}{CMS}
\recoObjectPlots{cms}{CMS}{jets}
\recoObjectPlots{cms}{CMS}{electrons}
\recoObjectPlots{cms}{CMS}{muons}
\recoObjectPlots{cms}{CMS}{photons}
\recoObjectPlots{cms}{CMS}{taus}